\documentclass[journal]{IEEEtran}

\usepackage{amsmath,amssymb,amsfonts}
\usepackage{graphicx}

\begin{document}

\title{A Fixed-Point Characterization of Embedded\\ Incremental SVD for Streaming Sensor Data}

\author{Brian~Shimabukuro% <-this % stops a space
\thanks{Manuscript prepared \today. Author contact: bhshimab@gmail.com.}}

\markboth{Preprint}%
{Shimabukuro: A Fixed-Point Characterization of Embedded Incremental SVD}

\maketitle

\begin{abstract}
Embedded sensing systems increasingly require SVD-grade signal processing for denoising, compression, and subspace tracking under tight latency, power, and memory constraints. Deployment on MCUs, FPGAs, and ASICs is impeded by the computational and latency cost of recomputing a full SVD for every window. This work develops fixed-point incremental variants of Brand-style iSVD, together with rank-thresholding policies for reduced-rank maintenance and a drift-aware forgetting strategy that avoids explicit downdates. We characterize the finite-precision behavior of the update chain numerically: loss of orthogonality is bounded and scales as $2^{-b}$ with fixed-point word length $b$, and periodic reorthogonalization trades a small cost for a lower error floor. Analytical complexity and cycle models quantify the per-sample latency advantage of incremental updates over batch recomputation. Across synthetic non-stationary low-rank streams, the pipelines maintain temporally coherent factorizations while reducing recomputation cost, yielding embedded-oriented guidance on when and how to employ incremental updaters for SVD workloads.
\end{abstract}

\begin{IEEEkeywords}
Singular value decomposition, incremental SVD, embedded systems, fixed-point arithmetic, FPGA, subspace tracking.
\end{IEEEkeywords}

\section{Introduction}
\IEEEPARstart{R}{eal-time} sensing applications find benefit from SVD analysis but are often constrained by FPGA/MCU power, memory, and latency bounds. Resource usage for full SVD solvers is high and does not scale well for large designs (a full SVD is $O(mn\min\{m,n\})$). Latency in successive full SVD calculations leaves many cycles between sample arrival and being ready for processing; additionally, per-sample latency is often required, something batch-computed SVDs cannot offer.

Such constraints arise across embedded sensing: structural health monitoring, MIMO precoding, and multichannel biomedical front-ends (EEG, ECG, EMG, PPG) all benefit from an online, low-dimensional subspace representation computed in chip fabric. In these settings a low-power, resource-tight, time-indexed SVD is useful as a feature-compaction front-end, and its viability on fixed-point hardware is the question this work addresses. We focus on the incremental SVD (iSVD), which updates a maintained factorization per sample rather than recomputing it, and we characterize its behavior under fixed-point arithmetic: how loss of orthogonality accumulates over a long update chain, how reduced-rank maintenance and forgetting policies behave, and how per-sample latency compares with batch recomputation.

\section{Incremental SVD}
The incremental SVD (iSVD) does not compute an entire decomposition from scratch but rather updates a precomputed factorization as new data rolls in~\cite{brand2006,brand2002}. Let $A \in \mathbb{R}^{m \times n}$ with SVD $A = U\Sigma V^\top$. When a new sample $b$ becomes available, we append it, $A_{\mathrm{new}} = [A;\, b]$, and find the updated SVD without full recomputation. Project the incoming vector onto the current basis, $z = bV$; capture the residual, $p = b - Vz^\top$; and form $v_\perp = p/\rho$, $\rho = \|p\|$. The problem condenses to the SVD of
\begin{equation}
K = \begin{bmatrix} \Sigma & 0 \\ z & \rho \end{bmatrix}.
\end{equation}
Computing $K = U_K \Sigma_K V_K^\top$ gives $\Sigma^+ = \Sigma_K$, $U^+ = [U;\,0]U_K$, $V^+ = [V,\, v_\perp]V_K$. This scales with channel count rather than window size, so increasing window size does not enlarge the problem. For a maintained rank-$r$ basis, the required SVD becomes an $(r+1)\times(r+1)$ problem, a stable rank-one modification of the factorization~\cite{bunch,gu}.

To match a sliding-window SVD, stale data must be dropped. A forgetting factor $\lambda$ (with optional weighting $\mu$) decays the old covariance, modifying $K$ to
\begin{equation}
K = \begin{bmatrix} \sqrt{\lambda}\,\Sigma & 0 \\ \mu z & \mu\rho \end{bmatrix},
\end{equation}
adding no complexity. This is an exponential fade rather than an exact removal.

\section{Latency and Complexity}
The latency of the batch SVD is heightened by the window size $m$: on the first sample of a window, one waits an additional $m \times T$ ($T =$ sample period) plus a full SVD computation before the factorization is complete. The iSVD computes an update every cycle, so latency is dependent only on the new factorization---single-sample latency regardless of downdate/forgetting method. Batch cycles are approximately $\mathrm{cycles}_{\mathrm{batch}} \approx S(n-1)(m+n+d)$ for $S$ Jacobi sweeps~\cite{vitis}; iSVD with a forgetting factor uses $\mathrm{cycles}_{\mathrm{forgetting}} \approx nr^2+r^3+nr$, and the downdate adds $mr^2$ for $\mathrm{cycles}_{\mathrm{downdate}} \approx nr^2+r^3+nr+mr^2$. For $m=64$, $n=8$, $r=3$, the batch SVD takes a few thousand cycles per computation, iSVD forgetting takes $\sim$200--300 cycles, and iSVD with a full downdate takes 1--2k cycles per sample.

These analytical models predict roughly an order-of-magnitude reduction in per-sample cycles for the incremental updaters relative to a full batch recomputation at the $m=64$, $n=8$, $r=3$ operating point. Synthesized FF/LUT/latency figures for the fixed-point iSVD updater on an FPGA target are the subject of ongoing work and will be reported in a subsequent revision; these are analytical cycle models, not synthesis measurements.

\section{Fixed-Point Characterization}
\label{sec:fixedpoint}
We study the finite-precision behavior of the Brand update chain directly. The maintained factors are quantized to a signed fixed-point format of word length $b$ (quantization step $2^{-b}$) after each update, and an identical sequence is run in double precision as a reference. We report the loss of orthogonality of the maintained basis, $\|I - V^\top V\|_F$, which is an intrinsic algebraic property of the current factors and the quantity most directly exposed to quantization. Streams are synthetic: $n=8$ channels drawn from a slowly drifting rank-3 subspace with small i.i.d.\ Gaussian noise and a regime change at the midpoint.

\begin{figure*}[!t]
\centering
\includegraphics[width=\textwidth]{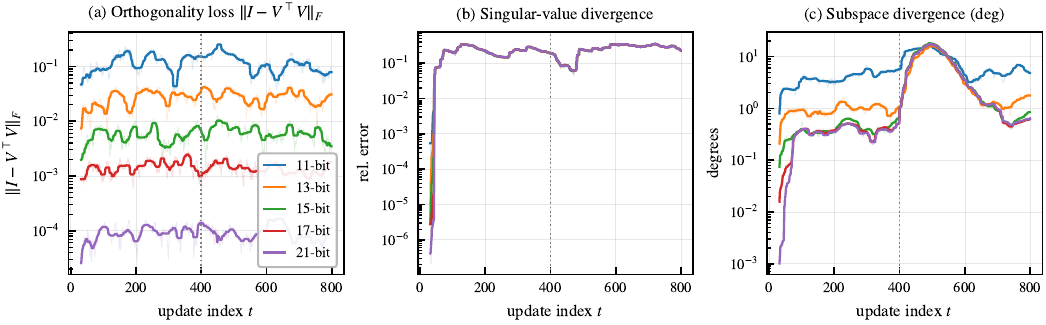}
\caption{Fixed-point iSVD error over the update chain across word lengths (dotted line = regime change). (a) Loss of orthogonality $\|I-V^\top V\|_F$, bounded and $2^{-b}$-ordered. (b) Singular-value divergence vs.\ the double-precision run, saturating independently of $b$. (c) Subspace divergence, $b$-ordered in steady state and tracking-dominated at the transition. Bold curves use a 21-sample moving median; raw per-step values are drawn faintly underneath.}
\label{fig:sweep}
\end{figure*}

\begin{figure}[!t]
\centering
\includegraphics[width=\columnwidth]{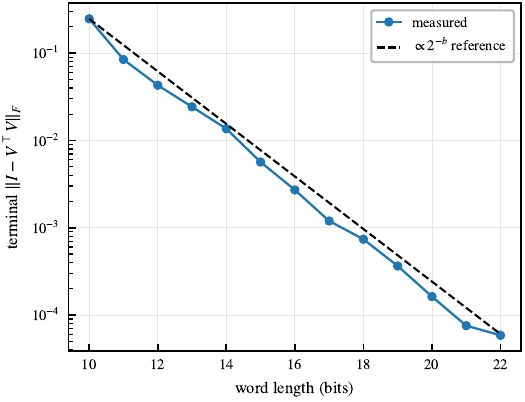}
\caption{Terminal orthogonality loss vs.\ word length. The finite-precision floor follows a $2^{-b}$ reference (measured slope $\approx -1.0$ per fractional bit).}
\label{fig:vsbits}
\end{figure}

Fig.~\ref{fig:sweep} tracks the three error measures over the update chain across word lengths. Loss of orthogonality separates cleanly by $b$ and, critically, remains bounded over the full chain rather than growing without limit, even with no reorthogonalization. Fig.~\ref{fig:vsbits} shows the terminal orthogonality loss as a function of word length: the error follows a $2^{-b}$ trend (measured slope $\approx -1.0$ per fractional bit), indicating that the finite-precision floor is set by the quantization step with a bounded constant. The singular-value divergence between the fixed-point and reference runs saturates independently of $b$; under forgetting, the two trajectories decorrelate within the memory window, so the singular values---a nonlinear functional of the whole trajectory---differ by the natural variability of the window rather than by quantization magnitude. Subspace divergence shows clean $b$-ordering in steady state but all word lengths converge at the regime change, where tracking error dominates quantization error.

\begin{figure}[!t]
\centering
\includegraphics[width=\columnwidth]{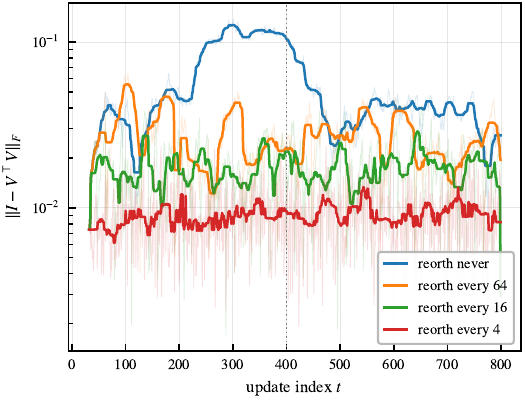}
\caption{Reorthogonalization period at a tight fixed-point word length. More frequent reorthogonalization lowers and flattens the orthogonality loss toward the quantization floor. Bold curves use a 21-sample moving median; raw per-step values are drawn faintly underneath.}
\label{fig:reorth}
\end{figure}

Fig.~\ref{fig:reorth} examines periodic reorthogonalization. Never reorthogonalizing lets the orthogonality loss drift upward; reorthogonalizing every $k$ updates lowers and flattens it toward the quantization floor, trading a periodic thin-QR cost for a bounded error. This is a fixed-point, hardware-oriented counterpart to Brand's open question on how often reorthogonalization is required~\cite{brand2006}.

\section{Decomposition Accuracy}
We compare the similarity of subspaces derived from each method (batch vs.\ iSVD with a forgetting factor vs.\ iSVD with downdating), windowing the iSVD methods at intervals that match the batch SVD. For window $k$, let the decomposition be $A_k = U S V^\top \overset{?}{=} U_d S_d V_d^\top \overset{?}{=} U_f S_f V_f^\top$, where subscript $d$ represents the downdating method and subscript $f$ the forgetting method. We compare the right singular subspaces by taking $V_r$, $V_{d,r}$, and $V_{f,r}$ and measuring $\tfrac{1}{r}\|V^\top V_d\|^2$, and similarly for the other two comparisons. Across 800 windows of a simulated dataset with a slowly varying rank-3 subspace populating 8 channels and small i.i.d.\ Gaussian noise, the difference in subspace representation between all methods is nearly negligible, on the order of $\Delta = 4\times10^{-4}$ in the worst case against the baseline for both iSVD methods and $5\times10^{-5}$ for the forgetting factor against the downdater. With full-rank retention, even a noisy dataset like the IMS bearing data~\cite{ims} sees the same results for all methods. The downdate method matches the iSVD exactly; the forgetting factor lags in accuracy, which the adaptive scheme of Section~\ref{sec:adaptive} addresses.

\section{Reduced-Rank Maintenance}
The precise downdate iSVD sees little benefit over a batch SVD if the entire decomposition is kept in memory: full-rank maintenance requires a full $n\times n$ SVD and an $(n-1)\times m$ QR decomposition every sample cycle. The benefit of a reduced $(r\times r)$ problem does not reveal itself unless $r \ll n$.

We have consistently found that keeping a rank-1 basis in memory solves the iSVD problem with the same subspace affinity as the batch SVD. For most datasets tested, the primary singular value was the only one to pass the threshold, in agreement with broadly generalized PCA thresholding recommendations (Jolliffe recommended a 70\%--90\% threshold from $\sigma_1$~\cite{jolliffe}). This is also justified by spectral-gap logic, where the gap between $\sigma_1$ and $\sigma_2$ (or more generally $\sigma_r$ and $\sigma_{r+1}$) is significant enough that a majority of the energy is concentrated in the primary subspace(s). The update complexity then scales to a $2\times2$ SVD problem, and any downdate requires only a thin $1\times m$ QR.

For gradual singular value descent, designers may keep more singular pairs while still reducing storage. However, including intermediate singular pairs introduces more error in the projection kernel, and only a full working rank eliminates these errors (subject to numerical precision); conversely, eliminating the smallest singular values retains enough similarity against the batch SVD. We therefore seek a threshold between these extremes that works without modifying the existing iSVD mechanics, and we avoid adaptable-rank thresholding, as pipelined paths cannot recover resources once the upper bound is fixed in RTL fabric. Gavish and Donoho~\cite{gavish} provided an optimal hard threshold of $\tfrac{4}{\sqrt{3}}\sqrt{n}\,\sigma$ for noise standard deviation $\sigma$. We additionally studied a hard relative threshold, discarding $\sigma_n \le \tau\sigma_1$ with a pre-sampled $\Sigma$. Empirically, $\tau \approx 0.2$ consistently gave minimal subspace variance between the iSVD and the baseline, retaining $>$98\% energy versus batch across stored modes while significantly reducing the maintained rank.

\section{A Scalable Adaptive Forgetting Factor}
\label{sec:adaptive}
The forgetting factor avoids the additional complexity of a full downdate and scales linearly with size. Recall that $\lambda$ weighs stale data such that a singular value in memory fades by $\lambda^k$ after $k$ steps (and optionally weighs new samples by $\lambda^{-1}$ when $\mu = \lambda^{-1}$, $0 < \lambda < 1$). This is a single-pole IIR filter acting on the covariance: $C_t = \lambda C_{t-1} + (1-\lambda)u_t$, with $u_t = x_t x_t^\top$.

Environments with stable subspace evolution (steady flight, rotating machinery at constant RPM, MIMO radios with a static scene) experience minimal subspace drift, and the fixed exponential weighting preserves subspace evolution with minimal error. The average right-subspace angle versus a reference batch SVD stays around $3^\circ$ for steady evolution but rises to around $26^\circ$ for non-steady evolution. Thus, for minimal resource usage, a simple exponential forgetting factor---implemented as a single scalar multiplication prior to the decomposition stage---suffices.

We now adapt this factor to non-stationarity without adding latency or modifying the update structure, in the spirit of variable forgetting factors for recursive estimation~\cite{cai} and subspace tracking~\cite{yang}.

\textit{Residual-based $\lambda_t$:} We form a forgetting factor from what the current subspace does not capture. Compute the unweighted residual $q = x_t - UU^\top x_t$ and normalize, $e_t = \|q\|^2/\|x_t\|^2$. Smooth with $\alpha$ to avoid jitter, $\hat{e}_t = \alpha\hat{e}_{t-1} + (1-\alpha)e_t$. Then bound to $[\lambda_{\min}, \lambda_{\max}]$:
\begin{equation}
\lambda_t = \max\!\big(\lambda_{\max} - \gamma[\hat{e}_t - e_0]_+,\ \lambda_{\min}\big),
\end{equation}
where $\gamma$ is a sensitivity parameter. The memory shortens with more unexplained energy and lengthens when less residual energy is detected.

\textit{Drift-based $\lambda_t$:} We adapt to drift from the current Brand step via a small angle from the projection energy,
\begin{equation}
\theta_t \approx \arccos\sqrt{\frac{\|p\|^2}{\|p\|^2 + \|x_t - Up\|^2}},
\end{equation}
where $p = U^\top x_t$. Comparing against a reference angle and bounding gives $\lambda_t = \max(\lambda_{\max} - |\kappa\,\theta_t/\theta_0|,\ \lambda_{\min})$.

The window size sets the operating point. On a steady subspace, large windows increase subspace error (pulling in old, slightly-rotated data) and very small windows raise variance from correlation loss; the window hits a critical point around 60, where the effective exponential memory matches the window size ($N_{\mathrm{eff}} \approx 1/(1-\lambda) = 50$ for $\lambda = 0.98$). The raw exponential factor is more linear than both adaptive factors and outperforms them at smaller window sizes, while the variable factors gain at larger windows as they tune bandwidth to observable drift. In noisier subspaces, the residual-based method outperforms the constant factor, while the drift-based method performs more poorly, likely a consequence of the angle extraction seeing noise from aggressive mapping.

\section{Conclusion}
This work characterizes the fixed-point behavior of a Brand-style incremental SVD for streaming sensor data on embedded platforms. The incremental updater lowers recompute cost relative to batch factorization while preserving decomposition accuracy, and its loss of orthogonality under quantization is bounded and scales as $2^{-b}$ with word length, with periodic reorthogonalization providing a tunable error floor. Reduced-rank maintenance and forgetting policies further reduce per-sample work, making the iSVD a practical replacement for batch factorization under strict latency, memory, and power budgets.

Future work will formalize the finite-precision error accumulation as an analytical bound, report synthesized FPGA resource and latency figures for the fixed-point updater, and evaluate the pipeline as a feature-compaction front-end on representative biomedical streams, providing task-level metrics to aid designers in practical, reproducible implementations.


\begin{thebibliography}{1}

\bibitem{brand2006}
M.~Brand, ``Fast low-rank modifications of the thin singular value decomposition,'' \emph{Linear Algebra Appl.}, vol.~415, no.~1, pp.~20--30, 2006.

\bibitem{brand2002}
M.~Brand, ``Incremental singular value decomposition of uncertain data with missing values,'' in \emph{Proc. Eur. Conf. Comput. Vis. (ECCV)}, Copenhagen, Denmark, 2002.

\bibitem{bunch}
J.~R. Bunch, C.~P. Nielsen, and D.~C. Sorensen, ``Rank-one modification of the symmetric eigenproblem,'' \emph{Numer. Math.}, vol.~31, no.~1, pp.~31--48, 1978.

\bibitem{gu}
M.~Gu and S.~C. Eisenstat, ``A stable and efficient algorithm for the rank-one modification of the SVD,'' \emph{SIAM J. Matrix Anal. Appl.}, vol.~15, no.~4, pp.~1153--1178, 1994.

\bibitem{jolliffe}
I.~T. Jolliffe, \emph{Principal Component Analysis}, 2nd~ed. New York, NY, USA: Springer, 2002.

\bibitem{gavish}
M.~Gavish and D.~L. Donoho, ``The optimal hard threshold for singular values is $4/\sqrt{3}$,'' \emph{IEEE Trans. Inf. Theory}, vol.~60, no.~8, pp.~5040--5053, 2014.

\bibitem{cai}
Y.~Cai and R.~C. de~Lamare, ``Low-complexity variable forgetting factor techniques for RLS algorithms in interference rejection applications,'' arXiv:1302.5960, Feb.~2013.

\bibitem{yang}
B.~Yang, ``Projection approximation subspace tracking,'' \emph{IEEE Trans. Signal Process.}, vol.~43, no.~1, pp.~95--107, 1995.

\bibitem{vitis}
AMD Xilinx, ``Vitis solver library benchmark: Singular value decomposition,'' Release 2024.2, 2024.

\bibitem{ims}
J.~Lee, H.~Qiu, G.~Yu, J.~Lin, and Rexnord Technical Services, ``IMS, University of Cincinnati. Bearing data set,'' NASA Prognostics Data Repository, 2007.

\end{thebibliography}
\end{document}